\RequirePackage{fix-cm}
\documentclass[fleqn,usenatbib]{mnras}

\usepackage{newtxtext,newtxmath}
\usepackage[T1]{fontenc}

\usepackage{graphicx}
\usepackage{amsmath}
\usepackage{xcolor}
\usepackage{xurl}

\hypersetup{
    hidelinks,
    pdftitle={Are Planets One-dimensional? Testing the Global-Mean Approximation for Primordial Magma Ocean Evolution},
    pdfauthor={Ruizhi Zhan, Harrison Nicholls, Oliver Shorttle, Daniel D. B. Koll}
}

\newcommand{\authororcid}[1]{\href{https://orcid.org/#1}{\includegraphics[width=8pt]{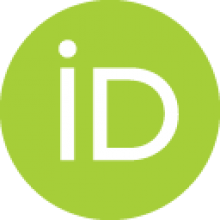}}}

\newcommand{\software}[1]{\par\noindent\textit{Software:} #1\par}

\providecommand{\aap}{Astronomy \& Astrophysics}

\title[Are Planets One-dimensional?]{Are Planets One-dimensional? Testing the Global-Mean Approximation for Primordial Magma Ocean Evolution}

\author[R. Zhan et al.]{
Ruizhi Zhan\,\authororcid{0009-0005-4936-7289},$^{1,2}$%
\thanks{Corresponding author. E-mail: \href{mailto:ruizhi.zhan@stu.pku.edu.cn}{ruizhi.zhan@stu.pku.edu.cn} (RZ)},
Harrison Nicholls\,\authororcid{0000-0002-8368-4641},$^{1}$%
\thanks{Corresponding author. E-mail: \href{mailto:harrison.nicholls@ast.cam.ac.uk}{harrison.nicholls@ast.cam.ac.uk} (HN)},
Oliver Shorttle\,\authororcid{0000-0002-8713-1446},$^{1,3}$
and Daniel D. B. Koll\,\authororcid{0000-0002-9076-6901}$^{2}$
\\
$^{1}$Institute of Astronomy, University of Cambridge, Madingley Road, Cambridge, CB3 0HA, United Kingdom\\
$^{2}$Department of Atmospheric and Oceanic Sciences, School of Physics, Peking University, 209 Chengfu Road, Haidian District, Beijing 100871, China\\
$^{3}$Department of Earth Sciences, University of Cambridge, Downing Street, Cambridge, CB2 3EQ, United Kingdom
}

\date{Accepted XXX. Received YYY; in original form ZZZ}
\pubyear{\the\year{}}

\begin{document}

\label{firstpage}
\pagerange{\pageref{firstpage}--\pageref{lastpage}}

\maketitle

\begin{abstract}
The earliest stages of rocky planets' evolution are known to shape their later habitability. Current models of these early stages, which simulate coupled atmosphere--interior evolution,  typically adopt one-dimensional approaches under a global-mean approximation. However, the strong day--night asymmetry in stellar radiation on synchronously rotating planets challenges the validity of this approach. Here, we investigate whether temperately irradiated, Earth-mass planets with cloud-free atmospheres can be treated as one-dimensional using the  \texttt{PROTEUS} evolution framework, the 3D general circulation model (GCM) \texttt{Isca}, and an analytical two-column framework. We select representative stages from \texttt{PROTEUS} simulations and perform \texttt{Isca} simulations, which show modest day--night differences in outgoing longwave radiation, maintained by nightside convection and an overturning circulation. The analysis suggests that radiative diffusion and surficial heat exchange damp day--night temperature contrasts, mitigating the effect of 3D atmospheric dynamics on secular thermal evolution. By varying surface thermal resistance in \texttt{PROTEUS}, we investigate the sensitivity of planetary evolution to perturbations in the magma--surface temperature difference, as a proxy for the potential effects of day--night surface temperature contrasts. These variations affect early mantle cooling and the timing of atmospheric water accumulation, but change magma ocean lifetimes by less than 10\% and atmospheric volatile inventories at solidification by only a few percent. Our results indicate that the global-mean approximation can reasonably capture the early thermal and volatile evolution of temperate rocky planets with thick, cloud-free atmospheres. These results support the use of 1D approaches to interpret rocky worlds' histories from present-day telescope observations.

\end{abstract}



\section{Introduction} 
\label{sec:intro}

Time-resolving the evolutionary pathways of rocky planets is necessary for predicting when and whether they transition to habitable conditions \citep{lichtenberg_constraining_2025}, and is essential for understanding conditions under which life arose on Earth \citep{catling_atmospheric_2017}. During rocky worlds' earliest stages, accretion and giant impacts are expected to melt their interiors, inducing extensive and prolonged magma oceans \citep[e.g.,][]{schaefer_review_2018}. As these magma oceans cool and crystallize, the volatile exchange between planetary interiors and atmospheres regulates atmospheric mass and composition, which in turn determine atmospheric radiative properties and interior heat loss \citep{elkins-tanton_linked_2008}. Together with atmospheric escape and stellar evolution \citep{rogers_road_2025}, these strongly coupled processes determine magma ocean lifetimes and the formation of secondary atmospheres, shaping the initial conditions for subsequent states measured and observed today \citep[e.g.,][]{matsui_evolution_1986,hamano_emergence_2013,lichtenberg_geophysical_2022,nicholls_redox_2024}. 

Coupled atmosphere--interior models have been widely used to investigate the evolution of rocky planets \citep{chili_protocol_2025}. Early models, developed following from empirical evidence for a lunar magma ocean, were applied to examine magma ocean cooling and chemical differentiation on the early Earth \citep{matsui_evolution_1986,abe_thermal_1997,teller_early_1973}. These models coupled mantle solidification and volatile outgassing to atmospheric radiative processes \citep{elkins-tanton_linked_2008,lebrun_thermal_2013}, and have since adopted increasingly complex treatments of radiative transfer \citep{nicholls_convective_2025}, atmospheric chemistry \citep{nicholls_escape_2025,tian_atmospheric_2024}, and volatile partitioning \citep{krissansen-totton_implications_2023,kite_exoplanet_2020}. Evolutionary models have also been applied to predict extra-terrestrial evolutionary pathways under different stellar irradiation and redox states \citep{hamano_emergence_2013,nicholls_chili_2026,calder_most_2026}, and to interpret observations of exoplanets' present-day conditions \citep{nicholls_escape_2025,cesario_reflation_2026}. These models generally adopt a global mean, 1D approximation, making numerical computations of these multi-physical systems feasible over Gyr timescales. This necessitates parameterisation of higher-dimensional physical processes (e.g., atmospheric convection). 

However, rocky planets may exhibit substantial horizontal variations that cannot be resolved by the global-mean approximation. Many close-in rocky exoplanets are expected to be tidally locked, with permanent daysides and nightsides \citep{seager_exoplanet_2010,nguyen_clouds_2024,valencia_diversity_2025}. If an atmosphere is present, the resulting asymmetric radiative forcing can drive atmospheric circulation that redistributes heat from day to night \citep{joshi_simulations_1997,merlis_atmospheric_2010}, with an efficiency that depends on atmospheric composition and temperature, stellar irradiation, and planetary rotation rate \citep{mills_utility_2013,koll_temperature_2016}. Some planets may develop large day--night temperature contrasts, as suggested for TOI-561\,b \citep{postolec_evolutionar_2026,teske_a_2025}, while others may approach the weak-temperature-gradient regime \citep{pierrehumbert_atmospheric_2019}, with small horizontal atmospheric temperature variations despite large surface temperature gradients \citep{merlis_atmospheric_2010,wordsworth_atmospheric_2015}.

Spatial inhomogeneities in planetary atmospheres and surface conditions may influence their long-term thermal evolution but remain unknown for Earth-like planets. For hot Jupiters, models accounting for distinct dayside and nightside atmospheres have predicted that asymmetric irradiation and atmospheric heat redistribution can produce nightside interior cooling fluxes several times ($\sim$2--6) larger than dayside values, thereby influencing long-term planetary evolution \citep{guillot_showman_2002,budaj_day_2012,spiegel_thermal_2013}. For airless rocky planets, \citet{herath_thermal_2024} predict that mantle cooling and crystallization can differ substantially between the dayside and nightside. Large day--night atmospheric contrasts do not necessarily imply substantial changes in global evolution, as their impact depends on the resulting variations in surface conditions and interior heat loss \citep{foley_whole_2016,nicholls_redox_2024}. This raises a fundamental question: To what extent can one-dimensional models capture the early evolution of rocky planets with substantial atmospheres?

An important step toward addressing this question is to identify the conditions under which spatial differences can significantly affect planetary evolution, before developing a fully coupled three-dimensional (3D) atmosphere–interior evolution model. 

In this work, we investigate whether one-dimensional models can reasonably capture the early thermal and volatile evolution of temperate, synchronously rotating rocky planets with thick, cloud-free atmospheres. Section~\ref{sec:method} describes the coupled evolution simulations with \texttt{PROTEUS} and the 3D GCM simulations with \texttt{Isca}. Section~\ref{sec:results} presents the baseline evolutionary simulations, quantifies day--night differences in outgoing longwave radiation at representative stages, and examines how day--night temperature contrasts vary with depth using an analytical two-column model. We then vary the surface thermal resistance to perturb magma--surface temperature difference, using this proxy approach to investigate the sensitivity of interior cooling and volatile evolution to day--night surface temperature contrasts. Section~\ref{sec:discussion} discusses the implications for globally averaged evolution models and the limitations of our approach. Section~\ref{sec:conclusions} concludes this paper.

\section{Methods}
\label{sec:method}

\subsection{Planetary Evolution Model: PROTEUS}

We model planetary evolution using \texttt{PROTEUS}: a 1D multiphysics simulation framework that numerically couples planetary geodynamics, atmospheric energy transport, volatile partitioning, and stellar evolution \citep{lichtenberg_proteus_2026,nicholls_redox_2024,lichtenberg_vertically_2021}. Mantle thermal evolution is modelled using \texttt{SPIDER} \citep{bower_numerical_2018,bower_retention_2022}, and atmospheric radiative-convective energy transport with \texttt{AGNI}. Volatiles are partitioned between the atmosphere and molten mantle at thermochemical equilibrium.

\texttt{AGNI} simulates the atmospheric temperature profile and surface temperature in radiative-convective equilibrium \citep{nicholls_agni_2025,nicholls_beyond_2026}. At each evolutionary timestep, the atmospheric solution is obtained for a given incident stellar flux $F_{\rm ins}$, magma temperature $T_{\rm m}$, and atmospheric composition determined by magma ocean outgassing. The resulting net upward energy flux $F_{\rm net}$ determines the rate of interior cooling \citep{nicholls_convective_2025}. We adopt the ideal-gas approximation for vapor densities while retaining temperature dependency heat capacities and other properties. Dry convection is parameterized using mixing-length theory under the Schwarzschild criterion \citep{joyce_mlt_2023,vitense_mlt_1953,marley_review_2015}. Sensible heat exchange between the surface and atmosphere is represented by a turbulent kinetic energy parameterization \citep{pierrehumbert_principles_2010,blackadar_mlt_1962}. Clouds, atmospheric rainout, and latent heat transport are disabled in these models.

The magma ocean and atmospheric surface are coupled through a parameterized conductive surface boundary layer (CBL), which follows Fourier's law,
\begin{equation}
    F_{\rm net}=\frac{k}{d}(T_{\rm m}-T_{\rm s}),
    \label{eq:cbl}
\end{equation}
where $T_{\rm s}$ is the physical surface temperature, $k$ is the CBL thermal conductivity, and $d$ is its geometric thickness. The CBL thickness controls the magma--surface temperature differences with a given internal heat flux. Other planetary evolution models calculate this thickness using boundary-layer theory for mantle convection \citep{schaefer_review_2018,lebrun_thermal_2013,solomatov_fluid_2000}. We prescribe $d$ as a constant input parameter in each \texttt{PROTEUS} simulation, allowing us to vary the relationship between the magma--surface temperature difference and the internal heat flux \citep{nicholls_chili_2026}.

Radiative transfer is calculated using \texttt{SOCRATES} \citep{edwards_studies_1996,manners_fast_2024,sergeev_socrates_2023}, with 48 bands each for longwave and shortwave radiation \citep{nicholls_convective_2025}\footnote{Honeyside/48 dataset: \url{https://doi.org/10.5281/zenodo.15799652}.}. Gaseous absorption is represented using correlated-$k$ distributions with the equivalent-extinction method \citep{amundsen_treatment_2017}. Rayleigh scattering is included.

We prescribe stellar irradiation using a fixed spectral shape from the SPHINX M-dwarf spectral grid \citep{iyer_sphinx_2023}. A time-dependent bolometric flux is interpolated from the \citet{spada_radius_2013} stellar-evolution tracks implemented in the \texttt{MORS} code \citep{johnstone_active_2021}. In \texttt{AGNI}, globally averaged irradiation is represented by adopting a stellar zenith angle of $48.19^\circ$ \citep{cronin_choice_2014} and an instellation scale factor of $0.375$, giving a global-mean incident stellar flux of approximately $F_{\rm ins}/4$ at the top of the atmosphere, where $F_{\rm ins}$ is the instellation \citep{stamnes_radiative_2017}.

Volatile outgassing and atmospheric composition are calculated using the \texttt{CALLIOPE} module at each PROTEUS timestep. Carbon, hydrogen, nitrogen, and sulphur (CHNS) are partitioned between the atmosphere and molten mantle according to volatile solubility laws, with atmospheric speciation determined by thermochemical equilibrium with the underlying melt \citep{nicholls_escape_2025,nicholls_redox_2024}. Mantle redox conditions are prescribed through the oxygen fugacity offset $\Delta\mathrm{IW}$, expressed in base-10 logarithmic units relative to the iron--w\"ustite (IW) buffer \citep{oneill_the_2002}. We neglect volatile partitioning into the solid mantle and subsequent volcanic degassing during solid-state evolution.

Atmospheric escape is calculated using the \texttt{ZEPHYRUS} module \citep{postolec_evolutionar_2026}, which adopts an energy-limited hydrodynamic escape formalism \citep{owen_atmospheric_2019,hunten_escape_1987,hazra_atmospheric_2025}. The time-dependent stellar X-ray and extreme-ultraviolet fluxes are provided by \texttt{MORS}. We adopt an escape efficiency of $0.1$ and an XUV absorption pressure of $5\times10^{-5}\,\mathrm{bar}$, assuming that the escaping outflow elemental composition set by magma ocean degassing \citep{owen_atmospheric_2019, yoshida_escape_2024}.

\subsection{General Circulation Model: Isca}

We use the general circulation model \texttt{Isca} \citep{vallis_isca_2018} to simulate atmospheric circulation at representative stages of planetary evolution, following the Isca--SOCRATES framework of \citet{thomson_effect_2019,zhan_reinterpreting_2026}. We adopt `T21' horizontal resolution, 40 unevenly spaced $\sigma$ layers, and the same \texttt{SOCRATES} radiative transfer approach used for \texttt{AGNI}. The atmosphere is assumed to be cloud-free and well mixed. We employ dry convective adjustment and neglect chemistry and phase changes. Additional numerical configurations, including the upper-atmosphere Rayleigh sponge layer \citep{fauchez_trappist_2021}, are described in Appendix \ref{si:model_configurations}.

The atmospheric lower boundary is represented by a thermally evolving slab with a heat capacity equivalent to that of a $5\,\mathrm{m}$-deep water layer \citep{heng_atmospheric_2011}. In addition to radiative and sensible heat exchange, we extend the model to include a spatially uniform internal heat flux $F_{\rm int}$ supplied from below. The surface has zero grey albedo and unit thermal emissivity.

All GCM simulations satisfy our dynamical convergence criterion based on atmospheric mean-flow kinetic energy \citep{sergeev_socrates_2023,chai_equilibration_2016}. We analyze outputs averaged over 500 model days. Dynamical convergence does not necessarily imply thermal equilibration throughout the atmosphere, particularly in deep atmospheres with long radiative adjustment timescales \citep{mayne_results_2017,wang_extremely_2020,auclair-desrotour_meta-modelling_2022}. An initial-condition sensitivity test shows close agreement between global-mean upper-atmospheric temperature profiles but persistent differences at depth. Details of the convergence diagnostics and sensitivity test are provided in Appendix \ref{appendix::gcm_validation}.

\subsection{Model Configurations and Parameter Space}
\label{sec:method_grid}

All simulations consider an Earth-mass planet orbiting a $0.2\,M_\odot$ star with an initial age of $0.1\,\mathrm{Gyr}$ and a representative M4.5V stellar spectrum \citep{iyer_sphinx_2023,reyle_10_2021}. The orbital distance is fixed at $0.07271\,\mathrm{AU}$, giving one present-day terrestrial instellation at a stellar age of $5\,\mathrm{Gyr}$.

The planetary evolution grid explores the effects of volatile inventory and mantle redox state. Motivated by estimates of Earth's interior volatile inventory and uncertainties in volatile delivery and retention \citep{wang_volatility_2019,krijt_chemical_2023,peslier_water_2017}, we combine initial mantle hydrogen inventories of $100$ and $1000$ ppm by mass (ppmw), elemental $\mathrm{C/H}$ mass ratios of $1$ and $2$, and oxygen fugacities of $\Delta\mathrm{IW}=+2$ and $+4$, giving eight baseline simulations. We fix the elemental $\mathrm{N/H}$ and $\mathrm{S/H}$ mass ratios at $0.5$ and $2.16$, respectively, and adopt $k=2\,\mathrm{W\,m^{-1}\,K^{-1}}$ and $d=0.01\,\mathrm{m}$ for the CBL. The mantle is initially fully molten, with radiogenic heating included and tidal heating disabled. Each simulation terminates at bulk mantle solidification ($\Phi_{\rm global}\leq0.01$, where $\Phi_{\rm global}$ is the global mantle melt mass fraction). Additional model configurations are provided in Appendix \ref{si:model_configurations}.

We initialize the \texttt{Isca} simulations using four representative states from each \texttt{PROTEUS} evolutionary simulation, corresponding to $F_{\rm int}=1000$, $100$, and $10\,\mathrm{W\,m^{-2}}$, and mantle solidification ($F_{\rm int}=0.19$--$4.03\,\mathrm{W\,m^{-2}}$). The atmospheric composition, surface pressure, and internal heat flux are obtained using linear interpolation where necessary, giving 32 GCM simulations.

We investigate the sensitivity of interior cooling and volatile evolution to changes in the magma--surface temperature difference as a proxy for the potential effects of day--night surface temperature contrasts. We vary the prescribed CBL thickness ($d=0.0001$, $0.01$, $0.1$, and $1\,\mathrm{m}$) in \texttt{PROTEUS}, keeping all other inputs fixed within each comparison.

\section{Results}
\label{sec:results}
\subsection{Planetary Evolution and Representative Atmospheric States}
\label{sec:results_evolution}

\begin{figure*}
    \centering
    \includegraphics[width=0.98\linewidth]{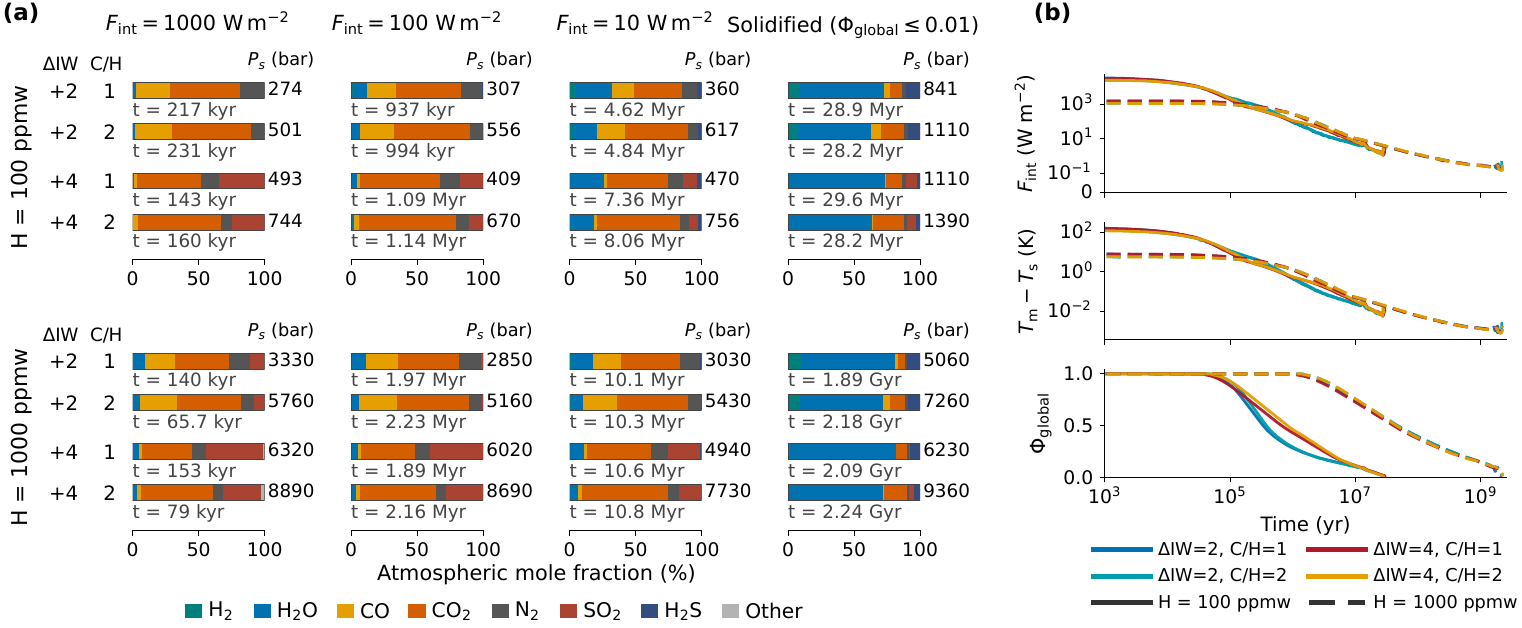}
    \caption{All magma oceans solidify, but larger initial volatile inventories prolong the magma ocean phase and produce more massive atmospheres. Panel (a) shows atmospheric mole fractions at $F_{\rm int}=1000$, $100$, and $10\,\mathrm{W\,m^{-2}}$, and at mantle solidification ($\Phi_{\rm global}\leq0.01$). Rows correspond to different values of $\Delta\mathrm{IW}$, $\mathrm{C/H}$, and initial mantle hydrogen inventory ($\mathrm{H}$). Colours identify molecular species; \textit{Other} includes $\mathrm{O_2}$, $\mathrm{NH_3}$, $\mathrm{CH_4}$, and $\mathrm{S_2}$. Labels give surface pressure $P_{\rm s}$ and elapsed time $t$. Panel (b) shows the evolution of the internal heat flux $F_{\rm int}$, magma--surface temperature difference $T_{\rm m}-T_{\rm s}$, and global mantle melt mass fraction $\Phi_{\rm global}$. Colours distinguish $\Delta\mathrm{IW}$ and $\mathrm{C/H}$, while solid and dashed lines denote $\mathrm{H}=100$ and $1000$ ppmw, respectively.
    }
    \label{fig:proteus_evolution}
\end{figure*}

All simulations evolve from initially fully molten mantles to solidification, with magma ocean lifetimes ranging from tens of millions to a few billion years (Figure~\ref{fig:proteus_evolution}). The internal heat flux $F_{\rm int}$ decreases rapidly at early times and by several orders of magnitude overall, while $\Phi_{\rm global}$ remains close to unity initially before decreasing as the mantle crystallizes. The relative contributions of interior cooling and stellar irradiation therefore change substantially over each simulation, with the ratio $F_{\rm ins}/F_{\rm int}$ increasing as the internal heat flux decreases.

As the mantle crystallizes, the atmospheres transition from carbon-rich to water-rich compositions. The lower solubility of carbon-bearing gases favors their earlier release, exposing them to atmospheric escape earlier, whereas $\mathrm{H_2O}$ is retained efficiently in silicate melt and increasingly outgassed as the molten reservoir shrinks \citep{bower_retention_2022,nicholls_redox_2024,calder_most_2026}. The early evolutionary states contain substantial $\mathrm{CO_2}$ and $\mathrm{CO}$, 
while $\mathrm{H_2O}$ becomes the dominant atmospheric species by solidification.

The initial volatile inventory has a much stronger effect on solidification time than $\mathrm{C/H}$ or mantle redox state within our grid. Increasing the initial mantle hydrogen inventory from $100$ to $1000$ ppmw prolongs the magma ocean lifetime by nearly two orders of magnitude, from approximately $28$--$30\,\mathrm{Myr}$ to $1.9$--$2.2\,\mathrm{Gyr}$. At fixed elemental ratios, increasing the hydrogen inventory also increases the carbon, nitrogen, and sulfur inventories. The resulting more massive atmospheres inhibit interior heat loss and delay solidification, consistent with previous coupled evolution models \citep{lebrun_thermal_2013,nicholls_redox_2024}. Increasing $\mathrm{C/H}$ raises the atmospheric pressure, while changing the mantle redox state alters gas speciation and consequently the atmospheric mean molecular weight. More oxidized conditions favor $\mathrm{CO_2}$ over $\mathrm{CO}$ and produce substantially more $\mathrm{SO_2}$, whereas less oxidized atmospheres retain more reduced species, including $\mathrm{H_2}$ and $\mathrm{H_2S}$ \citep{bower_retention_2022,gaillard_redox_2022}. 

\subsection{Evolution of Day--Night Thermal Emission and Heat Transport}
\label{sec:results_olr}

\begin{figure*}
    \centering
    \includegraphics[width=1.0\linewidth]{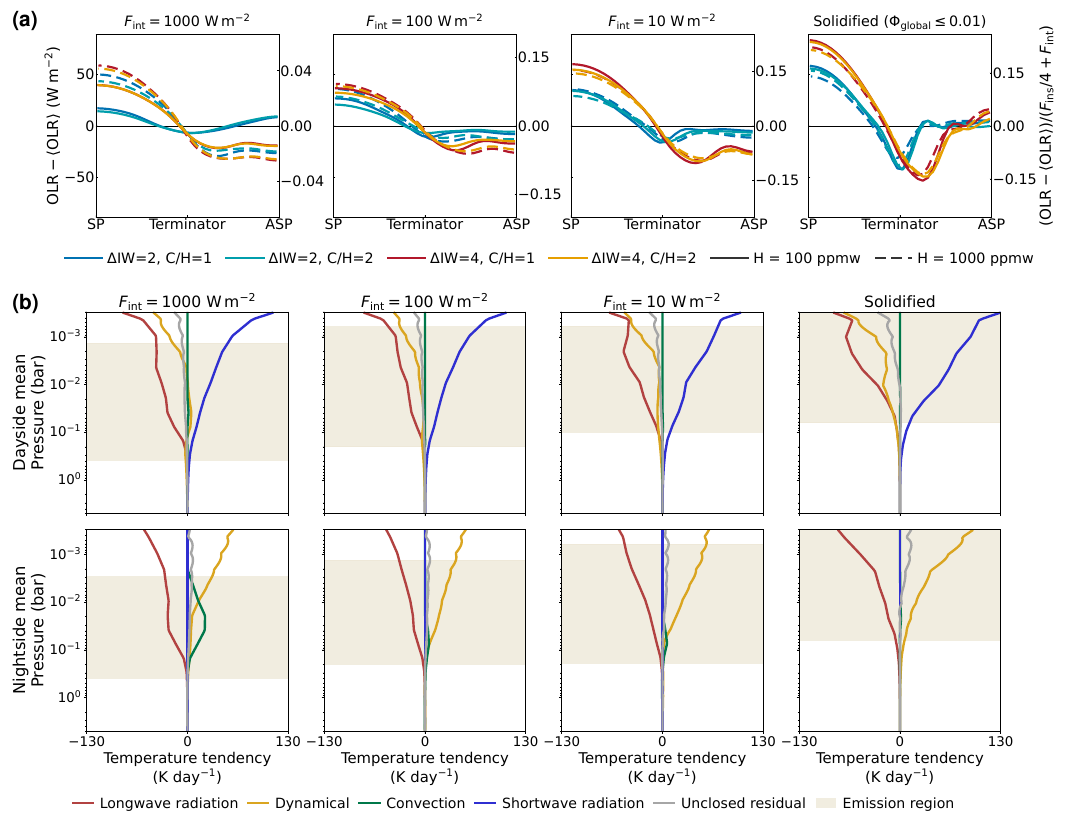}
    \caption{Day--night OLR contrasts remain modest throughout evolution, while the nightside thermal balance shifts from a convective--radiative to a radiative--dynamical balance. The four columns correspond to $F_{\rm int}=1000$, $100$, and $10\,\mathrm{W\,m^{-2}}$, and the solidified stage. Panel (a) shows deviations from the global-mean OLR (left axes) and deviations normalised by $F_{\rm ins}/4+F_{\rm int}$ (right axes), where $F_{\rm ins}$ is the instellation. At the solidified stage, $F_{\rm int}$ is set to zero for normalization. OLR is area-averaged over tidally locked longitude within $5^\circ$-wide latitude bands \citep[Appendix B]{koll_deciphering_2015}, with SP and ASP denoting the substellar and antistellar points, respectively. Colours distinguish $\Delta\mathrm{IW}$ and $\mathrm{C/H}$, while solid and dashed lines denote initial mantle hydrogen inventories of $100$ and $1000$ ppmw, respectively. Panel (b) shows the dayside (upper row) and nightside (lower row) mean temperature tendencies for the $\mathrm{H}=1000$ ppmw, $\Delta\mathrm{IW}=+4$, and $\mathrm{C/H}=2$ sequence. Shading marks the pressure range between 10\% and 90\% of the cumulative hemispheric OLR contribution, integrated downward from the top of the atmosphere. Grey lines show the residual required to close the temperature tendency budget, with $\partial T/\partial t\simeq0$ in the simulations.}
    \label{fig:olr_spatial}
\end{figure*}

Day--night differences in outgoing longwave radiation (OLR) remain modest throughout evolutionary stages (Figure~\ref{fig:olr_spatial}a). The OLR generally decreases from the substellar region to the nightside before increasing again toward the antistellar point. As the interior cools, the maximum deviation from the global-mean OLR, normalised by $F_{\rm ins}/4+F_{\rm int}$, generally increases from below $5\%$ at high internal heat flux to approximately $24\%$ at solidification. This increase partly reflects the decreasing normalization flux, as the absolute OLR deviations do not evolve monotonically. The increase in OLR toward the antistellar point is larger at later evolutionary stages, consistent with nightside subsidence and associated adiabatic warming within the day--night overturning circulation \citep{koll_temperature_2016,hammond_rotational_2021}.

The day--night distribution of OLR varies with the redox state, reflecting differences in atmospheric heat redistribution and infrared opacity. At comparable evolutionary stages, the more reducing $\Delta\mathrm{IW}=+2$ cases generally exhibit flatter OLR profiles than the more oxidizing $\Delta\mathrm{IW}=+4$ cases. The lower mean molecular weights associated with more reduced atmospheric compositions may favor more efficient large-scale wave adjustment and horizontal heat redistribution \citep{zhang_effects_2017}. In addition, differences in atmospheric composition changes infrared opacity and the pressure ranges contributing to OLR.

The modest day--night OLR contrasts are maintained by different physical processes as the interior cools, with the nightside temperature tendency budget transitioning from a convective--radiative balance to a radiative--dynamical balance. To investigate these processes, we examine the temperature tendency budget within the pressure ranges that account for most of each hemisphere's OLR (Figure~\ref{fig:olr_spatial}b). We diagnose these contributions using the temperature tendency equation in pressure coordinates, $\partial T/\partial t=Q_{\rm SW}+Q_{\rm LW}+Q_{\rm conv}-\mathbf{u}\cdot\nabla_p T-\omega(\partial T/\partial p-RT/(c_p p))$, where $Q_{\rm SW}$, $Q_{\rm LW}$, and $Q_{\rm conv}$ denote the shortwave, longwave, and convective temperature tendencies, respectively, and the final two terms together define the dynamical temperature tendency (Appendix \ref{app:spatial_structure}). At high internal heat flux, convective heating nearly balances longwave radiative cooling in the emitting layers on the nightside. As the internal heat flux decreases, convection weakens with the development of convectively stable layers, and dynamical warming becomes increasingly important on the nightside. At low internal heat flux, dynamical warming largely balances longwave radiative cooling on the nightside, while dynamical cooling balances net radiative heating on the dayside. In stably stratified regions, nightside subsidence contributes to dynamical warming \citep{koll_temperature_2016}. The horizontal distributions of temperature tendencies in Figure \ref{fig:mechanism_map} further illustrate this transition from a convective--radiative to a radiative--dynamical balance. 

\subsection{Analytical Estimates of Deep Atmospheric Day--Night Temperature Contrasts}
\label{sec:results_deep}
The thermal structure of the deep, optically thick atmosphere is less well constrained by the GCM simulations, motivating an analytical estimate of the day--night temperature contrast at depth. Appendix~\ref{appendix::init_state} shows that simulations with different initial conditions yield similar temperature profiles in the upper atmosphere ($p \lesssim 1$~bar), while deeper atmosphere remain sensitive to the initial conditions. This sensitivity is consistent with the long thermal adjustment timescales of deep atmospheres \citep{heng_atmospheric_2011,wang_extremely_2020,selsis_cool_2023}.

\begin{figure*}
    \centering
    \includegraphics[width=0.8\linewidth]{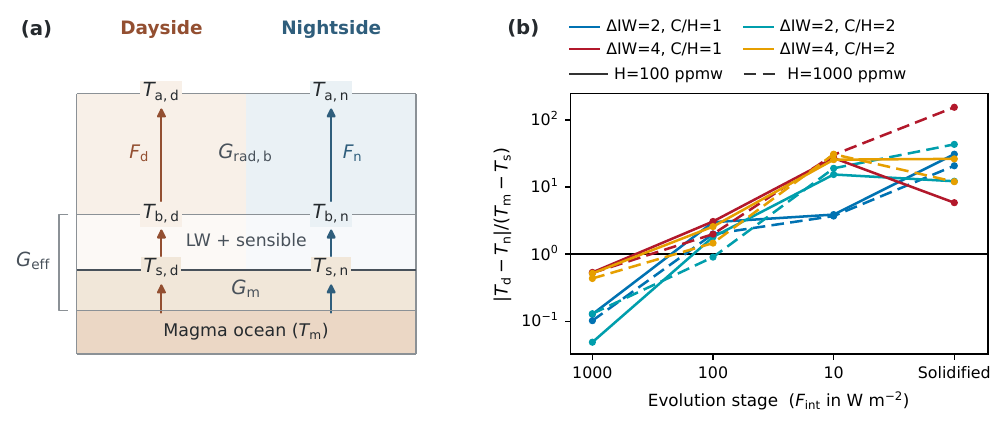}
    \caption{Panel (a) illustrates the analytical two-column model, with upper and lower boundaries $a$ and $b$ of the deep atmospheric layer, surface temperatures $T_{\rm s,d}$ and $T_{\rm s,n}$, and a common magma temperature $T_{\rm m}$.
    The upward heat fluxes $F_{\rm d}$ and $F_{\rm n}$ are determined by conduction through the CBL, surface heat exchange, and radiative diffusion.
    The thermal conductances $G_{\rm rad,b}$, $G_{\rm eff}$, and $G_{\rm m}$ are defined in the text.
    Panel (b) shows the ratio of the GCM day--night temperature contrasts at $1\,\mathrm{bar}$ to the magma--surface temperature differences in the reference \texttt{PROTEUS} simulations, $|T_{\rm d}-T_{\rm n}|/(T_{\rm m}-T_{\rm s})$.
    The horizontal black line denotes unity.
    Colours distinguish $\Delta\mathrm{IW}$ and $\mathrm{C/H}$, while solid and dashed lines denote initial mantle hydrogen inventories of $100$ and $1000$ ppmw, respectively.}
    \label{fig:skinvsgcm}
\end{figure*}

We represent the deep, optically thick dayside and nightside atmospheres using two columns overlying magma with a common temperature $T_{\rm m}$ (Figure~\ref{fig:skinvsgcm}a). Temperatures at the upper boundary $a$ are constrained by the GCM simulations, at a depth where most stellar irradiation has already been absorbed, while the lower boundary $b$ lies above the surface. Between $a$ and $b$, we assume steady radiative diffusion with a constant net upward radiative flux in each column \citep{pierrehumbert_principles_2010,heng_atmospheric_2011}, neglecting convection and horizontal heat transport. We assume the same relation between Rosseland optical depth and pressure in both columns, allowing temperature contrasts to be compared at equal pressure. Heat conducted from the magma through a thin conductive boundary layer is transferred to the atmosphere by net longwave radiation and sensible heat exchange at the surface. We take fluxes to be positive upward and define $\Delta X\equiv X_{\rm d}-X_{\rm n}$ and $\overline{X}\equiv(X_{\rm d}+X_{\rm n})/2$, where the subscripts $\rm d$ and $\rm n$ denote the dayside and nightside, respectively.

Conductive heat exchange with magma at a common temperature damps the day--night surface temperature contrast. For identical conductive boundary layers, the difference in upward heat flux from the magma is
\begin{equation}
  \Delta F=-G_{\rm m}\Delta T_{\rm s},
  \qquad
  G_{\rm m}=\frac{k}{d},
  \label{eq:surface_feedback}
\end{equation}
where $G_{\rm m}$ is the thermal conductance per unit area of the CBL. The warmer surface receives less heat from the magma because the magma--surface temperature difference is smaller. Longwave radiation and sensible heat exchange transmit this negative feedback to the atmosphere, damping the day--night temperature contrast near the surface.

Radiative diffusion and the surface feedback both attenuate the day--night temperature contrast with depth. To first order in the day--night temperature contrasts, the contrast at the lower boundary of the deep atmospheric layer, $\Delta T_{\rm b}$, is related to the imposed upper-boundary contrast $\Delta T_{\rm a}$ by
\begin{equation}
\begin{aligned}
  \Delta T_{\rm b}
  &\simeq
  \left(\frac{\overline{T}_{\rm a}}{\overline{T}_{\rm b}}\right)^3
  \frac{1}{1+G_{\rm eff}/G_{\rm rad,b}}\,\Delta T_{\rm a}, \\[3pt]
  G_{\rm eff}
  &= \frac{G_{\rm m}(4\varepsilon\sigma_{\rm SB}\overline{T}_{\rm b}^{\,3}+h_{\rm s})}{G_{\rm m}+4\varepsilon\sigma_{\rm SB}\overline{T}_{\rm s}^{\,3}+h_{\rm s}}, \\[3pt]
  G_{\rm rad,b}
  &= \frac{16\sigma_{\rm SB}\overline{T}_{\rm b}^{\,3}}{3(\tau_{\rm b}-\tau_{\rm a})}.
\end{aligned}
\label{eq:deep_contrast_attenuation}
\end{equation}
Here $\varepsilon$ is the effective surface--atmosphere emissivity, $\sigma_{\rm SB}$ is the Stefan--Boltzmann constant, $h_{\rm s}$ is the sensible heat exchange coefficient, and $\tau_{\rm b}-\tau_{\rm a}$ is the Rosseland optical thickness of the deep atmospheric layer. The effective thermal conductance $G_{\rm eff}$ relates the flux difference to the atmospheric temperature contrast through $\Delta F\simeq-G_{\rm eff}\Delta T_{\rm b}$, while the radiative conductance $G_{\rm rad,b}$ is the linearized radiative conductance across the deep atmospheric layer.

Both factors in Equation~\ref{eq:deep_contrast_attenuation} reduce the day--night atmospheric temperature contrast: $(\overline{T}_{\rm a}/\overline{T}_{\rm b})^3<1$ because an upward radiative flux requires temperature to increase with depth in the diffusion approximation, and $G_{\rm eff}/G_{\rm rad,b}>0$ because the warmer column receives less heat from the magma. The detailed solution in Appendix \ref{appendix:deep_contrast} shows that $|\Delta T|$ decreases monotonically from $a$ to $b$ when both columns carry heat upward. The surface energy balance further gives $|\Delta T_{\rm s}|\simeq(G_{\rm eff}/G_{\rm m})|\Delta T_{\rm b}|$, with $G_{\rm eff}/G_{\rm m}<1$ for upward heat transfer. As temperatures in the deep atmosphere remain sensitive to the initial conditions (Appendix \ref{appendix::init_state}), we adopt $1\,\mathrm{bar}$ as the reference pressure for the upper boundary. Given the small day--night temperature contrasts diagnosed from the GCM simulations at this pressure (below $1\,\mathrm{K}$ in all solidified cases), the day--night surface temperature contrasts are also expected to remain small under the assumptions of our analytical model. To guide the choice of CBL perturbations, we compare $|T_{\rm d}-T_{\rm n}|$ at $1\,\mathrm{bar}$ with $T_{\rm m}-T_{\rm s}$ in the reference \texttt{PROTEUS} simulations (Figure~\ref{fig:skinvsgcm}b). At fixed internal heat flux and thermal conductivity, their ratio provides a reference scale for the fractional change in CBL thickness required to produce a comparable perturbation to the magma--surface temperature difference.

\subsection{Sensitivity of Planetary Evolution to Surface Thermal Resistance}
\label{sec:results_evolution_sensitivity}

The ratio in Figure~\ref{fig:skinvsgcm}b guides the choice of CBL thickness perturbations used to test the sensitivity of interior cooling and volatile evolution. At fixed internal heat flux and thermal conductivity, the fractional change in the magma--surface temperature difference equals the fractional change in CBL thickness. The ratio exceeds unity in all cases at $F_{\rm int}=10\,\mathrm{W\,m^{-2}}$ and at solidification. To explore a broad range of perturbations, we vary the CBL thickness from $0.0001$ to $1\,\mathrm{m}$, spanning two orders of magnitude on either side of the reference value of $0.01\,\mathrm{m}$. These experiments use perturbations to the magma--surface temperature difference as a proxy for assessing the potential evolutionary effects of day--night surface temperature contrasts.

\begin{figure*}
    \centering
    \includegraphics[width=0.5\linewidth]{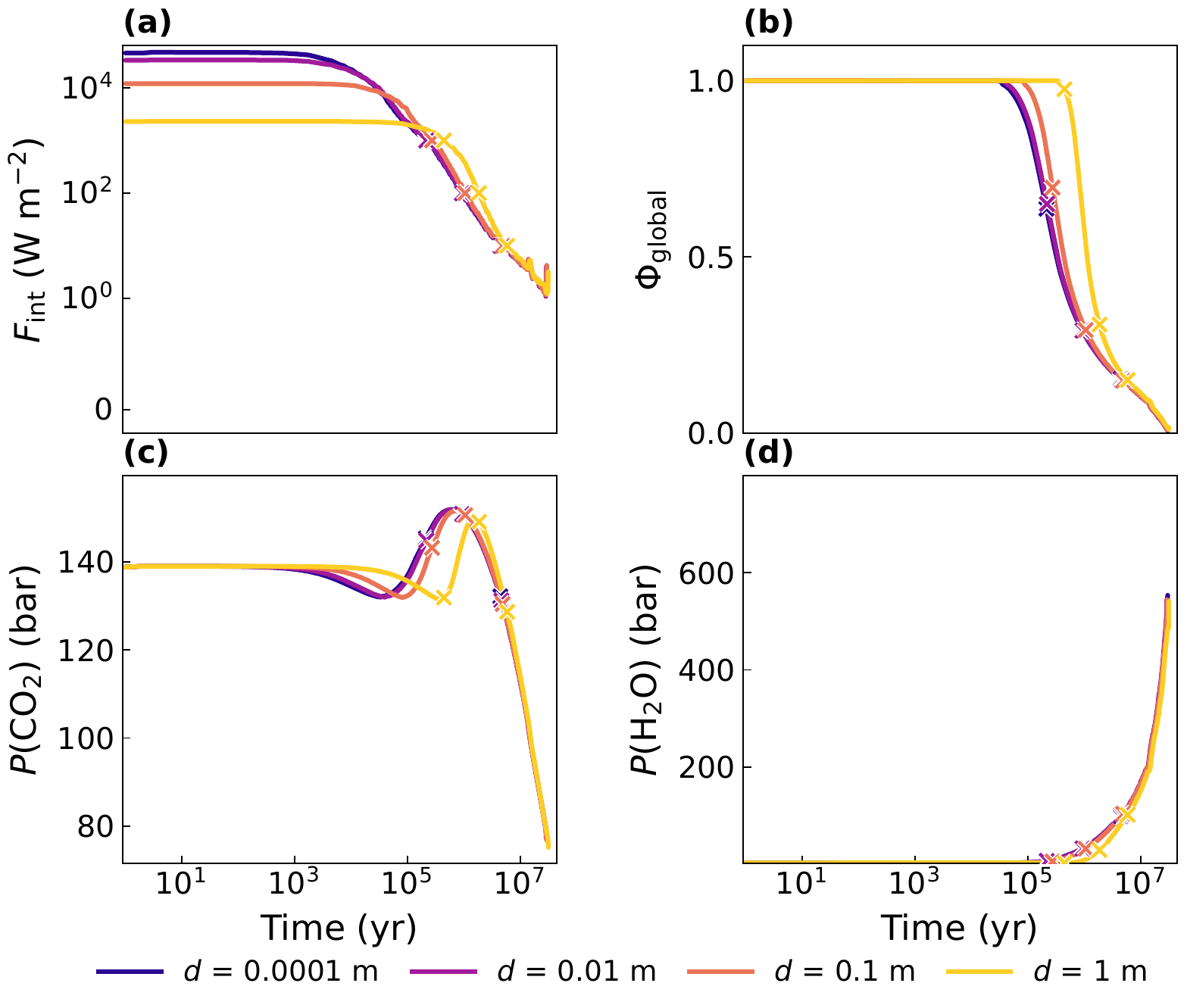}
    \caption{Increasing surface thermal resistance delays early mantle cooling and atmospheric volatile evolution but has little effect on magma ocean lifetime or atmospheric volatile inventories at solidification. Results are shown for $\Delta\mathrm{IW}=+2$, $\mathrm{C/H}=1$, and an initial mantle hydrogen inventory of $100$ ppmw. Dark purple, magenta, orange, and yellow lines denote CBL thicknesses of $d=0.0001$, $0.01$, $0.1$, and $1\,\mathrm{m}$, respectively. Panels show (a) internal heat flux, (b) global mantle melt mass fraction, (c) atmospheric $\mathrm{CO_2}$ partial pressure, and (d) atmospheric $\mathrm{H_2O}$ partial pressure. Crosses mark the times at which $F_{\rm int}$ decreases through $1000$, $100$, and $10\,\mathrm{W\,m^{-2}}$.}
    \label{fig:sensitivity_skin}
\end{figure*}

Increasing surface thermal resistance delays early mantle cooling but has little effect on the magma ocean lifetime. In our simulations, increasing the CBL thickness reduces the early internal heat flux and prolongs the period during which the mantle remains substantially molten (Figure~\ref{fig:sensitivity_skin}a and b). Despite these differences in early cooling, the simulations reach solidification at similar times, varying by less than $\sim10\%$.

Surface thermal resistance has a greater effect on the timing of atmospheric volatile evolution than on the volatile inventories at solidification. Slower mantle cooling delays crystallization and water release from the melt \citep{bower_retention_2022,lebrun_thermal_2013}, shifting the rapid accumulation of atmospheric $\mathrm{H_2O}$ toward later times (Figure~\ref{fig:sensitivity_skin}d). Changes in $\mathrm{CO_2}$ partial pressure are similarly delayed, while the partial pressures of both species approach comparable values at solidification. Their retained atmospheric masses differ by only a few percent across the tested boundary-layer thicknesses, much less than the differences arising from the initial volatile inventory and mantle redox state in the reference simulations.

\section{Discussion}
\label{sec:discussion}

Under the volatile-rich, temperate conditions considered here, day--night atmospheric contrasts are modest. Our results suggest that these contrasts have limited effects on early thermal and volatile evolution, supporting the use of a global-mean approximation. The differences in magma ocean lifetimes across our sensitivity experiments are well below the Gyr-scale uncertainties in age estimates for many M-dwarf host stars \citep{gaidos_time_2023}.

The applicability of the global-mean approximation may depend on several physical processes not considered here, including spatial variations in the magma ocean, clouds and atmospheric chemistry. A heterogeneous magma ocean could amplify surface temperature contrasts and produce spatially varying volatile release \citep{herath_thermal_2024}. Clouds could reduce day--night temperature contrasts. Reflective dayside clouds can cool the dayside by reducing absorbed stellar radiation, while nightside clouds can warm the nightside and inhibit global cooling by reducing nightside OLR \citep{yang_stabilizing_2013,turbet_daynight_2021}. Chemical gradients may also persist even when day--night temperature contrasts are small. Photolysis of $\mathrm{H_2O}$ and $\mathrm{CO_2}$ provides spatially varying chemical sources and sinks, while nightside condensation could reduce the local water vapour abundance \citep{ranjan_importance_2023,shao_localtime_2022}. Spatial variations in the abundances of infrared absorbers could affect both the day--night temperature contrast and the global-mean OLR.

The limits of the global-mean approximation remain uncertain for planets with smaller volatile inventories and different orbital configurations. Lower volatile inventories may result in thinner atmospheres or nearly airless conditions during evolution, potentially allowing substantial day--night differences in mantle cooling and crystallisation \citep{herath_thermal_2024}. Stronger rotational constraints on close-in, synchronously rotating planets may reduce the efficiency of atmospheric heat redistribution, particularly for hot or thin atmospheres \citep{tan_atmospheric_2020,koll_temperature_2016}. Eccentricity-driven tidal heating can sustain nightside melting, while intense stellar XUV irradiation can drive atmospheric escape, potentially resulting in preferential hydrogen loss \citep{herath_thermal_2024,murray-clay_atmospheric_2009,luger_extreme_2015}. 

Beyond the secondary atmospheres considered here, weak horizontal temperature gradients have also been found in GCM simulations of tidally locked, temperate, hydrogen-rich sub-Neptunes \citep{innes_atmospheric_2021}. For sub-Neptunes with substantial gaseous envelopes, long-term evolution also involves envelope cooling and contraction. Studies of strongly irradiated gas giants demonstrate that day--night differences in intrinsic heat flux can affect global cooling even when the deep interior has a uniform entropy \citep{budaj_day_2012}. It remains unclear whether such differences in intrinsic heat flux are significant for the long-term cooling and contraction of temperate sub-Neptunes.

\section{Conclusions}
\label{sec:conclusions}

When are global-mean approximations valid for modelling the interior cooling and volatile evolution of synchronously rotating, Earth-mass planets? Here, we have applied the \texttt{PROTEUS} numerical simulation framework to numerically evolve modelled planets through their primordial magma ocean phases, up to solidification. We applied \texttt{Isca} to simulate the atmospheric circulation and dynamics at four points of each simulated pathway. Then, using an analytical two-column framework, we then examined the day--night temperature contrasts in their deep atmospheres. By varying surface thermal resistance, we investigated the sensitivity of planetary evolution to perturbations in the magma--surface temperature difference, used as a proxy for the potential effects of day--night surface temperature contrasts. 

Our key findings are:

\begin{itemize}

    \item The initial volatile content of Earth-mass planets strongly influences magma ocean lifetimes, while atmospheric compositions evolve from carbon-rich to water-rich as early magma oceans crystallise, consistent with 1D modelling in the established literature.

    \item GCM simulations show that convective and advective heat transport maintain relatively uniform radiative emission during early magma ocean periods. Day--night variations in OLR remain modest across all of the sampled stages.  Our analytical two-column framework indicates that temperature contrasts will decrease with atmospheric depth, through radiative diffusion.

    \item Spatial differences proxied by perturbations to the magma--surface temperature differences marginally affect early mantle cooling and the timing of atmospheric water accumulation. They change magma ocean lifetimes by less than $\sim10\%$, and atmospheric volatile inventories at solidification by only a few percent.

\end{itemize}

These results support the use of global-mean (i.e., one-dimensional) evolution models to interpret the histories of temperate rocky planets  from present-day telescope observations.

\section*{Acknowledgements}
R.Z. acknowledges international research visit scholarship from Peking University. H.N. and O.S. acknowledges support from the Science and Technology Facilities Council (grant UKRI1184). D.D.B.K. acknowledges support from the National Natural Science Foundation of China (NSFC) under grant number 42250410318.

R.Z. and H.N. contributed equally to this work and share first authorship. They jointly formulated the research question, designed the simulations, analysed the results, and wrote the manuscript. R.Z. performed the PROTEUS planetary evolution and Isca atmospheric circulation simulations in close collaboration with H.N. R.Z. also developed the analytical model. O.S. and D.K. provided scientific guidance and contributed to the interpretation and discussion of the results and revising the manuscript. D.K. also provided computational resources.

RZ used OpenAI's large language models (ChatGPT and Codex) to assist with language refinement and figure preparation while preparing the submitted version of this manuscript. The \texttt{PROTEUS} developers used Anthropic's Claude LLM to assist with model and code development. All LLM outputs were reviewed and verified by the authors.

\section*{Data Availability}

The data and analysis scripts underlying this article will be made publicly available on Zenodo upon acceptance of the manuscript. Until then, the data are available from the corresponding authors upon reasonable request.

\software{PROTEUS \citep{lichtenberg_proteus_2026},
          Isca \citep{vallis_isca_2018},
          SOCRATES \citep{edwards_studies_1996,manners_fast_2024},
          AGNI \citep{nicholls_agni_2025},
          SPIDER \citep{bower_numerical_2018},
          CALLIOPE \citep{bower_retention_2022,nicholls_redox_2024,nicholls_escape_2025},
          MORS \citep{johnstone_active_2021},
          \href{https://github.com/FormingWorlds/ZEPHYRUS/releases/tag/25.03.11}{ZEPHYRUS v25.03.11}}

\bibliographystyle{mnras}
\bibliography{references}

\appendix
\section{Additional Model Configurations}
\label{si:model_configurations}

The \texttt{PROTEUS} simulations adopt a fixed numerical configuration across the evolutionary model grid. The interior is initialised with an isentropic thermal profile characterized by a reference entropy of $3000\,\mathrm{J\,kg^{-1}\,K^{-1}}$. \texttt{SPIDER} uses 80 radial levels and a core radius equal to $0.55$ times the interior radius. The core is treated as a spatially unresolved of heat reservoir. \texttt{AGNI} uses 50 atmospheric layers with an upper boundary at $0.1\,\mathrm{Pa}$.

The \texttt{Isca} simulations use triangular spectral truncation at total wavenumber 21 (T21), corresponding to a $64\times32$ longitude--latitude Gaussian grid, with 40 unevenly spaced layers in the $\sigma$ coordinate, where $P_s$ denotes surface pressure. Of these layers, 27 lie above $P=0.1P_s$ and 13 below. Atmospheric composition is spatially uniform and remains fixed throughout each simulation. Given the deep atmospheres predicted by \texttt{PROTEUS}, we reduce the influence of surface drag on atmospheric circulation by adopting a momentum roughness length of $z_{0,m}=10^{-5}\,\mathrm{m}$. A weak upper-atmosphere Rayleigh sponge layer is applied at pressures below $100\,\mathrm{Pa}$ to reduce spurious wave reflections from the model top \citep{fauchez_trappist_2021}. The slab at bottom has an areal heat capacity of $2.0644\times10^7\,\mathrm{J\,m^{-2}\,K^{-1}}$, equivalent to that of a $5\,\mathrm{m}$-deep water layer, and represents a finite heat reservoir rather than a liquid-water ocean \citep{heng_atmospheric_2011}. Its temperature evolves through net radiative heating, sensible heat exchange, and the prescribed internal heat flux $F_{\rm int}$, with positive $F_{\rm int}$ heating the slab. The atmosphere is initialised with an isothermal profile with a temperature ranging between $800$ and $1000\,\mathrm{K}$.

\section{General Circulation Model Convergence and Sensitivity to Initial Conditions}
\label{appendix::gcm_validation}
\subsection{Dynamical convergence}
\label{appendix::convergence}

We assess the dynamical convergence of the simulated circulation using the kinetic energy of the output-period mean flow \citep[e.g.,][]{chai_equilibration_2016,sergeev_socrates_2023}. Under the hydrostatic assumption, we calculate the column-integrated mean-flow kinetic energy from the horizontal winds,
\begin{equation}
E_K = \sum_k \frac{\overline{u}_k^2+\overline{v}_k^2}{2}\frac{\overline{\Delta p}_k}{g},
\label{eq:validation_ke}
\end{equation}
where $u_k$ and $v_k$ are the horizontal wind components, $\Delta p_k/g$ is the atmospheric mass per unit area in layer $k$, and the overbar denotes a temporal average over an output period of 10, 15 or 20 model days. We take the global area-weighted mean of the column integral for each kinetic energy diagnostic.

We examine whether averaging the winds over each output period affects our dynamical convergence assessment by using snapshots saved at 120 s intervals from one representative simulation. We calculate the transient eddy kinetic energy (EKE) as
\begin{equation}
E_{\rm EKE} = \sum_k \frac{\overline{(u_k'^2+v_k'^2)\Delta p_k}}{2g},
\label{eq:validation_eke}
\end{equation}
where primes denote deviations from the corresponding output-period mean winds. The total horizontal kinetic energy also includes a cross term from temporal correlations between wind anomalies and layer mass, $C_{\rm KE} = \sum_k \frac{\overline{u}_k\,\overline{u'_k\Delta p_k}+\overline{v}_k\,\overline{v'_k\Delta p_k}}{g}.$ To account for temporal variations in layer mass, we calculate $E_{\rm tot}$ directly from the instantaneous winds and layer masses before averaging over each output period. Equivalently, $E_{\rm tot}=E_K^{\rm snap}+E_{\rm EKE}+C_{\rm KE}$, where $E_K^{\rm snap}$ is calculated using the output-period mean winds and snapshot-averaged layer masses.

We assess dynamical convergence based on the variability of kinetic energy over the final 500 model days. For each kinetic energy time series, we evaluate a 200-model-day duration-weighted moving average at one-model-day intervals. The criterion is met if all smoothed values over the final 500 model days lie within $10\%$ of the duration-weighted mean of the unsmoothed diagnostic over the same interval. We use this reference mean to normalise the plotted deviations.

\begin{figure*}
    \centering
    \includegraphics[width=0.85\linewidth]{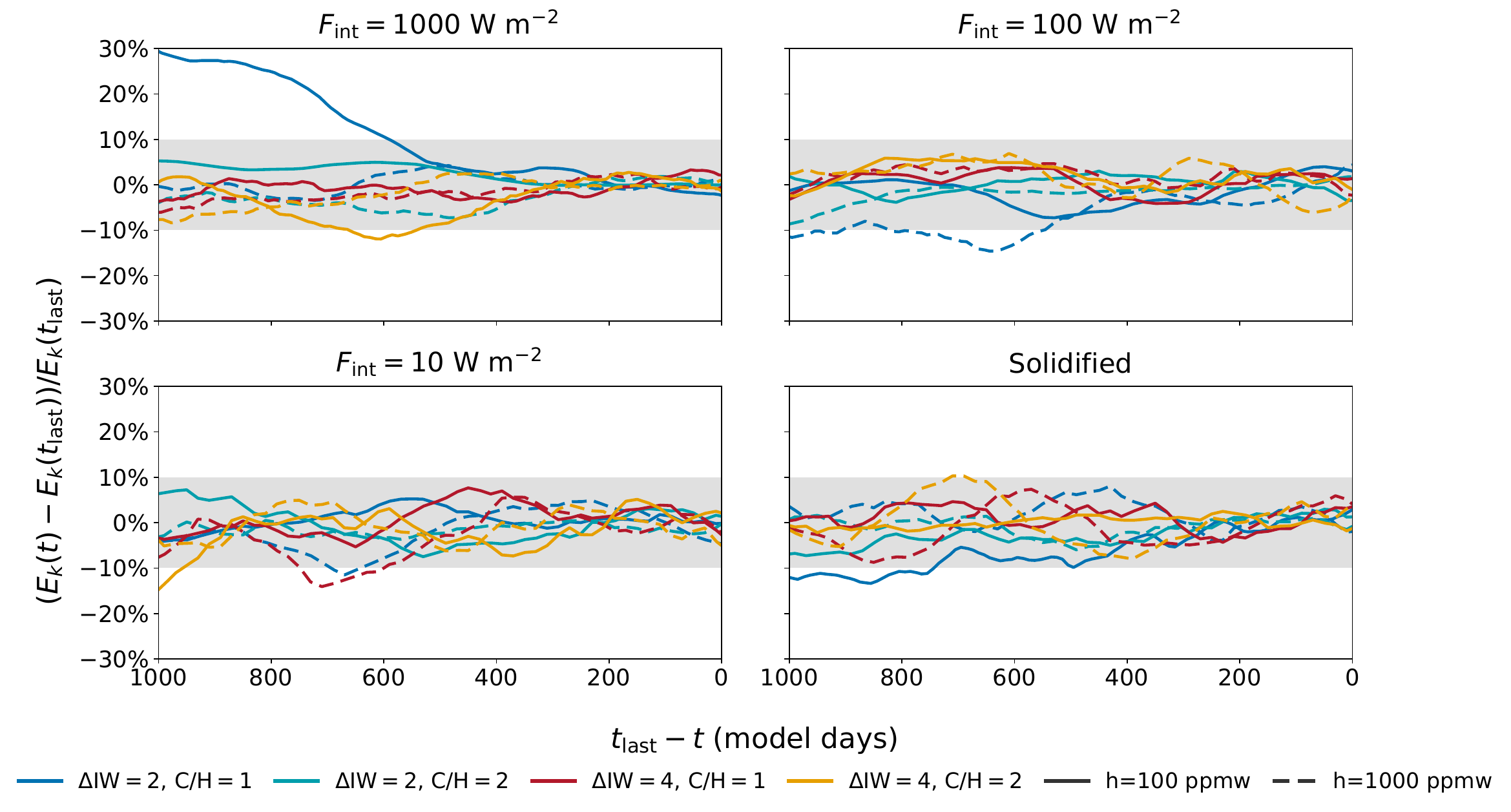}
    \caption{All 32 GCM simulations satisfy the dynamical convergence criterion based on mean-flow kinetic energy. Lines show 200-model-day, duration-weighted moving averages sampled daily, expressed as percentage deviations from the duration-weighted mean of the unsmoothed series over the final 500 model days. Time advances from left to right, with zero marking each simulation's last output. Panels show internal heat fluxes $F_{\rm int}$ of $1000$, $100$, and $10\ \mathrm{W\,m^{-2}}$, and the solidified states. Colours distinguish $\Delta\mathrm{IW}$ and C/H. Solid and dashed lines denote initial mantle hydrogen inventories of $100$ and $1000$ ppmw, respectively. The grey shading marks deviations within $\pm10\%$ of the reference mean.}
    \label{fig:kinetic_convergence}
\end{figure*}

All 32 simulations satisfy the mean-flow kinetic energy criterion (Fig.~\ref{fig:kinetic_convergence}), although their adjustment timescales vary across the model grid. This diagnostic does not establish thermal equilibration throughout the atmosphere. Slow thermal adjustment can persist after the circulation satisfies the dynamical convergence criterion, particularly in deep atmospheres with long radiative adjustment timescales \citep{mayne_results_2017,wang_extremely_2020}.

\begin{figure*}
    \centering
    \includegraphics[width=0.35\linewidth]{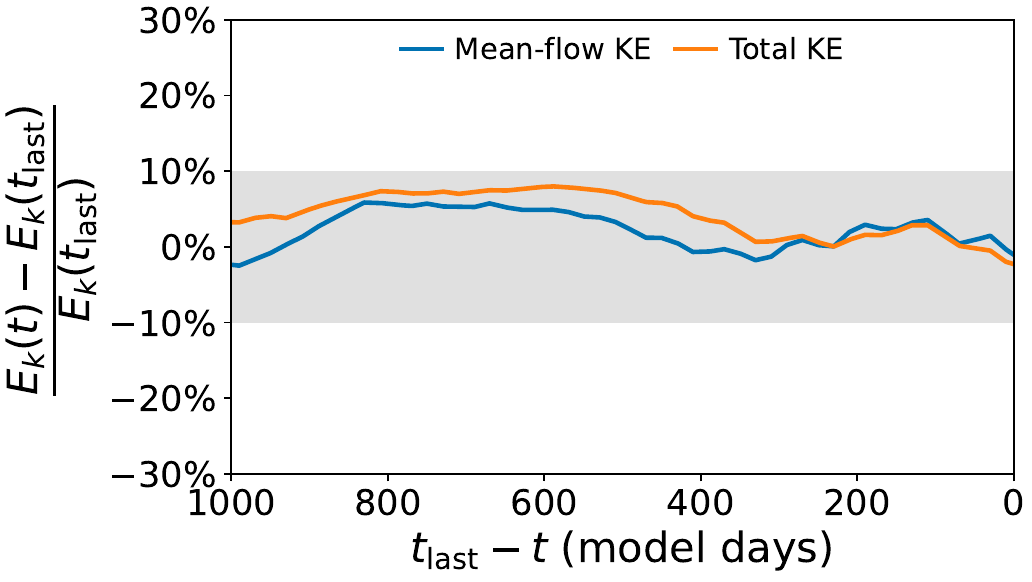}
    \caption{Including transient wind fluctuations does not change the dynamical convergence assessment for the representative simulation ($\Delta\mathrm{IW}=+4$, $\mathrm{C/H}=2$, $H=100$ ppmw, and $F_{\rm int}=100\ \mathrm{W\,m^{-2}}$). The blue line shows the mean-flow kinetic energy, while orange line shows the total horizontal kinetic energy from dynamical time-step (120 s) snapshots, including transient fluctuations and the cross term. Lines show 200-model-day, duration-weighted moving averages sampled daily, expressed as percentage deviations from their respective duration-weighted means over the final 500 model days. The grey shading marks deviations within $\pm10\%$. Time advances from left to right, with zero marking the last output.}
    \label{fig:eke_convergence}
\end{figure*}

Including transient wind fluctuations does not change the dynamical convergence assessment for the simulation with snapshots (Fig.~\ref{fig:eke_convergence}). The maximum absolute deviation of the smoothed transient EKE over the final 500 model days is $13.35\%$, exceeding the $10\%$ threshold. The corresponding deviations for $E_K$ and $E_{\rm tot}$ are $3.55\%$ and $6.83\%$, respectively, both within the convergence criterion.


\subsection{Sensitivity to initial conditions}
\label{appendix::init_state}

\begin{figure*} 
    \centering
    \includegraphics[width=0.6\linewidth]{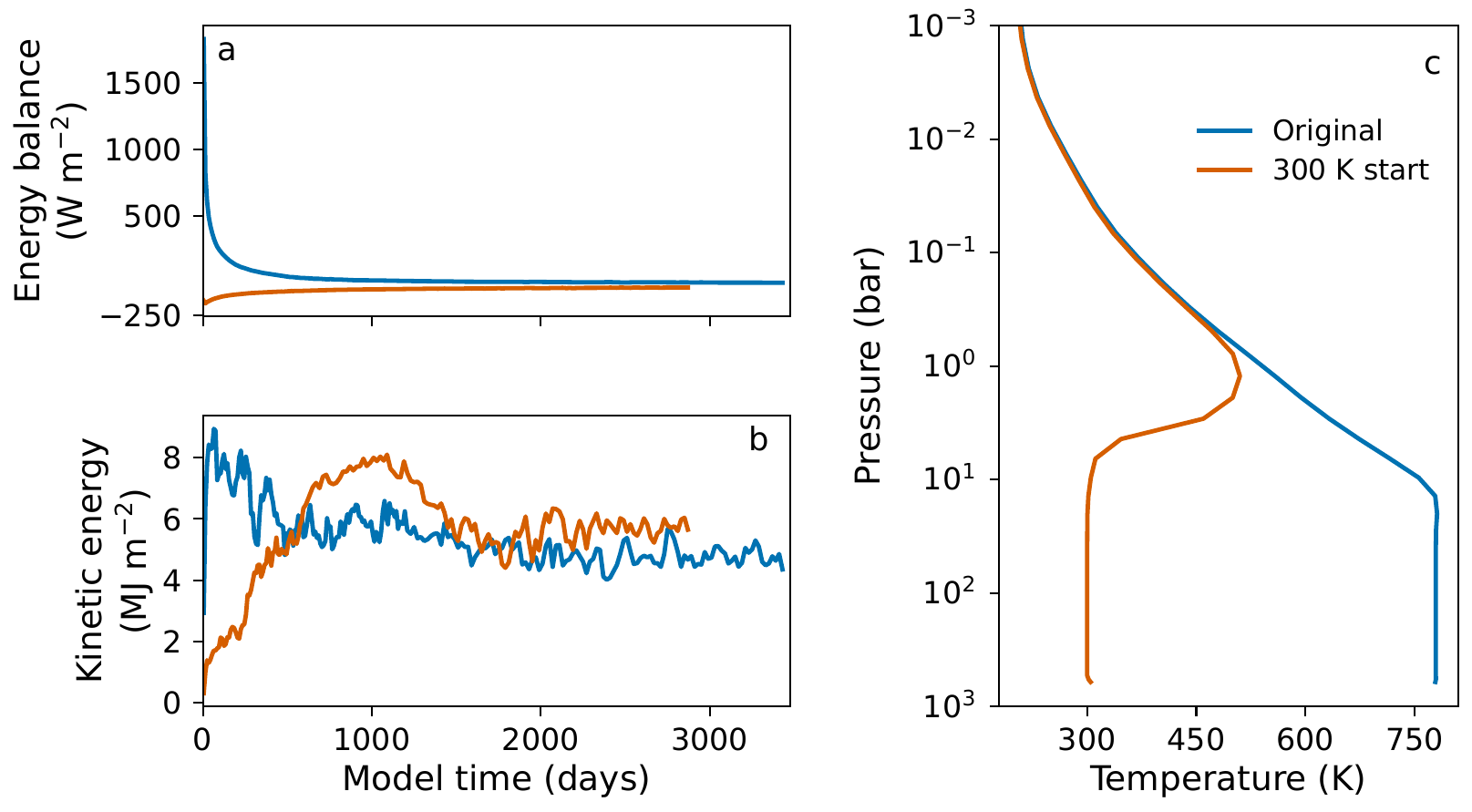}
    \caption{The upper-atmospheric global-mean temperature profiles are similar despite persistent sensitivity to the initial temperature at depth. Results are shown for a simulation with an internal heat flux $F_{\rm int}=10\,\mathrm{W\,m^{-2}}$. Blue and orange lines represent the original initialization and initialization at $300\,\mathrm{K}$, respectively. Panel (a) shows the global energy budget, defined as outgoing longwave radiation (OLR) minus absorbed stellar radiation (ASR) and the imposed internal heat flux, $\mathrm{OLR}-\mathrm{ASR}-F_{\mathrm{int}}$. Negative values indicate net energy uptake by the atmosphere--surface system. Panel (b) shows globally averaged, column-integrated horizontal kinetic energy calculated from output-period-mean winds. Panel (c) shows global-mean temperature--pressure profiles, with close agreement in the upper atmosphere and substantial differences at depth.}
    \label{fig:init}
\end{figure*}

The initial-condition sensitivity test shows that the global-mean temperature profiles in the upper atmosphere ($p \lesssim 1\,\mathrm{bar}$) are weakly sensitive to initialization, while temperatures in deeper layers remain strongly dependent on the initial conditions. We repeat one simulation with an initial temperature of 300 K. The cold-start simulation maintains a negative global energy imbalance, indicating continued net energy uptake during its thermal adjustment (Figure \ref{fig:init}a). Both simulations satisfy the dynamical convergence criterion (Figure \ref{fig:init}b). Despite their different initial states, the simulations produce closely matching upper-atmospheric temperature profiles: the global-mean temperatures differ by no more than approximately $4.2\,\mathrm{K}$ over the pressure range $10^{-3}$--$10^{-1}\,\mathrm{bar}$ (Figure \ref{fig:init}c). In contrast, the deep atmosphere retains a strong dependence on its initial thermal state, consistent with substantially slower thermal adjustment at high pressures. This comparison supports the limited sensitivity of the upper-atmospheric structure to initialization and is relevant to photospheric layers located within this pressure range.

\section{Temperature Tendency Diagnostics and Spatial Structure of the Emitting Atmosphere}
\label{app:spatial_structure}

The dynamical temperature tendency combines horizontal and vertical temperature advection with adiabatic heating and cooling. In the temperature tendency equation given in the main text, $\mathbf{u}$ is the horizontal velocity, $\nabla_p$ is the horizontal gradient at constant pressure, $\omega=Dp/Dt$ is the pressure-coordinate vertical velocity (positive for descent), and $R$ and $c_p$ are the specific gas constant and specific heat capacity at constant pressure, respectively. The residual required to close the temperature tendency balance may arise from errors in offline numerical differentiation, unresolved correlations from temporal averaging, and model tendencies not included in the diagnostics.

\begin{figure*}
    \centering
    \includegraphics[width=0.98\linewidth]{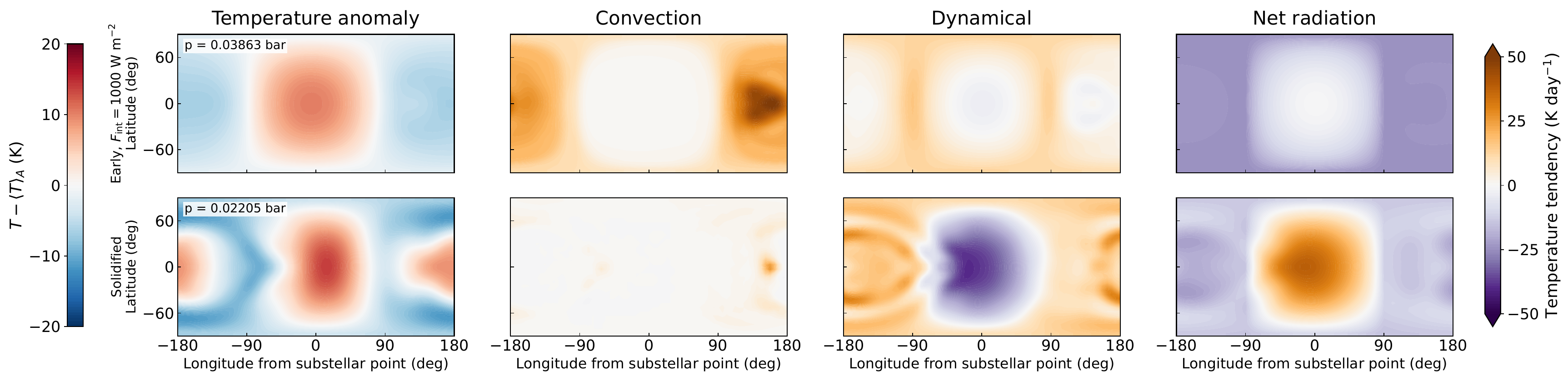}
    \caption{The thermal balance shifts from convective--radiative to radiative--dynamical as the interior cools. The representative case has $\mathrm{H}=1000$ ppmw, $\Delta\mathrm{IW}=+4$, and $\mathrm{C/H}=2$. The upper row shows the early state at $F_{\rm int}=1000\,\mathrm{W\,m^{-2}}$, and the lower row shows the solidified state, evaluated at their respective peak emission pressures. Columns show temperature anomalies relative to the global mean at each pressure, convective heating, the combined horizontal and vertical dynamical temperature tendencies (dynamical), and net radiative heating (SW + LW). Fields are averaged over the final 500 model days. Colour scales are shared between rows, with ranges of $\pm20\,\mathrm{K}$ for temperature and $\pm50\,\mathrm{K\,day^{-1}}$ for tendencies. The substellar point is at $0^\circ$ longitude and the antistellar point at $\pm180^\circ$.}
    \label{fig:mechanism_map}
\end{figure*}

The spatial distributions of temperature and heating tendencies in the emitting atmosphere illustrate the transition from a convective--radiative to a radiative--dynamical thermal balance as the interior cools. Figure~\ref{fig:mechanism_map} shows these distributions near the peak of escaping thermal emission at two evolutionary stages. At high internal heat flux, temperatures are highest near the substellar point, while convection provides substantial heating in regions of nightside radiative cooling. At solidification, convection becomes negligible at the emitting level, and the dynamical temperature tendency largely balances net radiative heating on the dayside and radiative cooling on the nightside. The resulting temperature distribution also exhibits a secondary warm region on the nightside, where dynamical warming is particularly pronounced.

\section{Analytical derivation of day--night temperature contrast attenuation}
\label{appendix:deep_contrast}

Within each column, the heat conducted from the magma balances the net upward heat flux from the surface to the atmosphere. Let $\mathrm{i}\in\{\mathrm{d},\mathrm{n}\}$ denote the dayside or nightside column. We write $T_{\rm m}$ for the common magma temperature, $T_{\rm s,i}$ for the surface temperature, and $T_{\rm b,i}$ for the air temperature at the lower atmospheric boundary. Neglecting direct stellar heating, latent heat exchange, and heat storage at the surface, the conductive heat flux through the CBL (Equation~\ref{eq:cbl}) balances the sum of net longwave and sensible heat flux from the surface:
\begin{align}
  F_{\rm i} &= G_{\rm m}(T_{\rm m}-T_{\rm s,i}),
  \qquad G_{\rm m}=\frac{k}{d},
  \label{eq:deep_conductive_flux}\\
  F_{\rm i} &= \varepsilon\sigma_{\rm SB}(T_{\rm s,i}^4-T_{\rm b,i}^4)
       + h_{\rm s}(T_{\rm s,i}-T_{\rm b,i}).
  \label{eq:deep_surface_exchange}
\end{align}
We use the same $k$, $d$, $\varepsilon$, and $h_{\rm s}$ in both columns. Since the columns also share the same $T_{\rm m}$, subtracting their conductive fluxes gives $\Delta F=-G_{\rm m}\Delta T_{\rm s}$, as in Equation~\ref{eq:surface_feedback}. This relation holds exactly for the assumed conductive boundary layers.

Linearizing the surficial heat exchange relates the day--night heat flux difference to the temperature contrasts at the lower boundary. Using the definitions of the day--night mean $\overline{T}$ and difference $\Delta T$ given in Section~\ref{sec:results_deep}, $\Delta(T^4)$ can be written as
\begin{equation}
    \Delta(T^4)=4\overline{T}^{\,3}\Delta T
    +\overline{T}(\Delta T)^3.
\end{equation}Keeping the first-order terms in $\Delta T_{\rm s}$ and $\Delta T_{\rm b}$, Equation~\ref{eq:deep_surface_exchange} gives
\begin{equation}
  \Delta F\simeq G_{\rm s}\Delta T_{\rm s}-G_{\rm b}\Delta T_{\rm b},
\end{equation}
where
\begin{equation}
  G_{\rm s}=4\varepsilon\sigma_{\rm SB}\overline{T}_{\rm s}^{\,3}+h_{\rm s},
  \qquad
  G_{\rm b}=4\varepsilon\sigma_{\rm SB}\overline{T}_{\rm b}^{\,3}+h_{\rm s}.
\end{equation}
Here $\overline{T}_{\rm s}$ and $\overline{T}_{\rm b}$ are the day--night mean temperatures at the surface and at the lower atmospheric boundary, respectively. The coefficients $G_{\rm s}$ and $G_{\rm b}$ describe the linearized responses of surface heat exchange to changes in the surface and lower-boundary atmospheric temperatures, respectively. Combining the linearized flux difference with $\Delta F=-G_{\rm m}\Delta T_{\rm s}$ gives
\begin{equation}
\begin{aligned}
  \Delta T_{\rm s}\simeq\frac{G_{\rm b}}{G_{\rm m}+G_{\rm s}}\,\Delta T_{\rm b},
  \qquad
  \Delta F\simeq-G_{\rm eff}\,\Delta T_{\rm b},
  \qquad
  G_{\rm eff}=\frac{G_{\rm m}G_{\rm b}}{G_{\rm m}+G_{\rm s}}.
  \label{eq:deep_flux_response}
\end{aligned}
\end{equation}
Since $G_{\rm m}$, $G_{\rm s}$, and $G_{\rm b}$ are positive, the column with warmer air at its lower boundary also has a warmer surface and receives less heat from the magma.

Radiative diffusion determines how the flux difference affects the temperature contrast between the upper boundary $\mathrm{a}$ and the lower boundary $\mathrm{b}$. We take altitude $z$ to increase upward and Rosseland optical depth $\tau$ to increase downward. With density $\rho$, Rosseland mean mass opacity $\kappa_{\rm R}$, and gravitational acceleration $g$, hydrostatic balance gives $d\tau=-\kappa_{\rm R}\rho\,dz=(\kappa_{\rm R}/g)\,dp$. In the diffusion approximation \citep{pierrehumbert_principles_2010,heng_atmospheric_2011}, the upward radiative flux in each column is
\begin{equation}
  F_{\rm i}=-\frac{4\sigma_{\rm SB}}{3\kappa_{\rm R}\rho}
       \frac{dT_{\rm i}^4}{dz}
     =\frac{4\sigma_{\rm SB}}{3}\frac{dT_{\rm i}^4}{d\tau}.
  \label{eq:deep_diffusion}
\end{equation}
Under the assumption of steady radiative diffusion with no local energy sources or sinks, the radiative flux is constant with depth within each column. Integration from $\mathrm{a}$ gives
\begin{equation}
  T_{\rm i}^4(\tau)=T_{\rm a,i}^4
  +\frac{3F_{\rm i}}{4\sigma_{\rm SB}}(\tau-\tau_{\rm a}).
\end{equation}
We assume that both columns share the same $\tau(p)$, so that temperatures at a common optical depth are also compared at equal pressure. Subtracting the two temperature profiles and expanding to first order gives
\begin{equation}
  \overline{T}(\tau)^3\Delta T(\tau)
  \simeq \overline{T}_{\rm a}^{\,3}\Delta T_{\rm a}
       +\frac{3(\tau-\tau_{\rm a})}{16\sigma_{\rm SB}}\,\Delta F.
  \label{eq:deep_diffusive_contrast}
\end{equation}

The lower boundary condition determines $\Delta T_{\rm b}$ for a given upper-boundary contrast $\Delta T_{\rm a}$. Evaluating Equation~\ref{eq:deep_diffusive_contrast} at $\tau_{\rm b}$ and substituting $\Delta F\simeq-G_{\rm eff}\Delta T_{\rm b}$ gives
\begin{equation}
  \left[
    \overline{T}_{\rm b}^{\,3}
    +\frac{3(\tau_{\rm b}-\tau_{\rm a})G_{\rm eff}}{16\sigma_{\rm SB}}
  \right]\Delta T_{\rm b}
  \simeq \overline{T}_{\rm a}^{\,3}\Delta T_{\rm a} .
\end{equation}
Defining the linearized radiative conductance across the deep layer as $G_{\rm rad,b}=16\sigma_{\rm SB}\overline{T}_{\rm b}^{\,3}/[3(\tau_{\rm b}-\tau_{\rm a})]$ gives the result in Equation~\ref{eq:deep_contrast_attenuation},
\begin{equation}
  \Delta T_{\rm b}\simeq
  \left(\frac{\overline{T}_{\rm a}}{\overline{T}_{\rm b}}\right)^3
  \frac{1}{1+G_{\rm eff}/G_{\rm rad,b}}\,\Delta T_{\rm a} .
\end{equation}

The magnitude of day--night temperature contrast decreases monotonically with depth between $\mathrm{a}$ and $\mathrm{b}$ when both columns carry heat upward. Taking the difference between Equation~\ref{eq:deep_diffusive_contrast} at $\tau$ and at $\tau_{\rm b}$, and substituting Equation~\ref{eq:deep_flux_response}, gives
\begin{equation}
  \Delta T(\tau)\simeq
  \frac{\displaystyle
    \overline{T}_{\rm b}^{\,3}
    +\frac{3G_{\rm eff}}{16\sigma_{\rm SB}}(\tau_{\rm b}-\tau)}
       {\overline{T}(\tau)^3}\,\Delta T_{\rm b},
  \qquad \tau_{\rm a}\leq\tau\leq\tau_{\rm b} .
  \label{eq:deep_vertical_contrast}
\end{equation}
As depth increases, the numerator decreases and remains positive. The denominator increases because $F_{\rm i}>0$ requires temperature to increase with $\tau$ in each column (Equation~\ref{eq:deep_diffusion}). Thus, for either sign of a non-zero $\Delta T_{\rm a}$, the temperature contrast retains its sign and $|\Delta T|$ decreases throughout the layer.

The surface energy balance further reduces in the magnitude of day--night temperature contrast at the surface. For upward heat transfer, Equation~\ref{eq:deep_surface_exchange} requires $T_{\rm s,i}>T_{\rm b,i}$ in each column. It follows that $\overline{T}_{\rm s}>\overline{T}_{\rm b}$ and $G_{\rm s}\geq G_{\rm b}>0$. Since $G_{\rm m}>0$, Equation~\ref{eq:deep_flux_response} gives
\begin{equation}
  |\Delta T_{\rm s}|\simeq\frac{G_{\rm eff}}{G_{\rm m}}\,|\Delta T_{\rm b}|,
  \qquad
  0<\frac{G_{\rm eff}}{G_{\rm m}}=\frac{G_{\rm b}}{G_{\rm m}+G_{\rm s}}<1 .
\end{equation}
For a non-zero upper-boundary contrast, the first-order solution therefore gives $|\Delta T_{\rm s}|<|\Delta T_{\rm b}|<|\Delta T_{\rm a}|$. Under the model assumptions, the day--night temperature contrast at the surface is smaller in magnitude than the GCM-constrained temperature contrast at $\mathrm{a}$.

\bsp
\label{lastpage}
\end{document}